\documentclass{iucrjournals}

\usepackage{tabularx}
\usepackage{microtype}
\usepackage{todonotes}
\usepackage{tikz}
\usetikzlibrary{shapes.geometric, arrows.meta, positioning, calc}

\newcommand{\tool}[1]{{\ttfamily\def\_{\textunderscore\allowbreak}#1}}

\title{Developing a Super Intelligence (SI) agent system for NCNR tools and data}

\author[a]{Arin Joshi\IUCrEmaillink{arin.joshi@nist.gov}\IUCrAufn{These authors contributed equally to this work.}}
\author[a]{Minjae Youn\IUCrEmaillink{minjae.youn@nist.gov}\IUCrAufn[1]{}}
\author[a]{Brian B. Maranville\IUCrEmaillink{brian.maranville@nist.gov}}
\author[a,b,c]{William D. Ratcliff\IUCrCemaillink{william.ratcliff@nist.gov}}
\author[a]{Alan Munter\IUCrCemaillink{alan.munter@nist.gov}}

\affil[a]{NIST Center for Neutron Research, National Institute of Standards and Technology, Gaithersburg, MD 20899, USA}
\affil[b]{Department of Materials Science and Engineering, University of Maryland, College Park, MD 20742, USA}
\affil[c]{Department of Physics, University of Maryland, College Park, MD 20742, USA}

\begin{document}
\nolinenumbers
\maketitle

\begin{synopsis}
Connecting a language-model agent to the existing services of the NIST Center for Neutron Research suggests that a facility's readiness for artificial intelligence rests mainly on prior investment in programmatic access to data, metadata, and reduction software.
\end{synopsis}

\begin{abstract}
Large language model (LLM) agents are increasingly proposed as a way to help researchers work with instruments, data, and software of user facilities, but less attention has been given to what a facility must already have in place for such an agent to be useful. This question is examined by CHRNS-SI, an agent built on NIST's on-premises RChat LLM service for the NIST's Center for Neutron Research (NCNR), which hosts hundreds of guest researchers each year across 28 instruments. CHRNS-SI gives the model access to 20 tools through the Model Context Protocol, covering instrument schedules, raw data catalogs, experiment logsheets, the personnel directory, live helium inventory, retrieval over facility documentation, and the reductus reflectometry reduction service. Most of these tools are thin wrappers over application programming interfaces (APIs) that the facility developed in the past, and reductus was integrated with no changes to its code. This experience suggests that a facility's SI-readiness depends on mature, programmatically accessible data, metadata, and reduction infrastructure. Building on that infrastructure, the agent changes what users can do with it. Users can discover tools and options they did not know existed, and a single request can combine information from several services that previously had to be used one at a time. The same tools also form the basis for agentic workflows, which CHRNS-SI does not yet implement.
\end{abstract}


\section{Introduction}\label{sec:intro}

Large language models (LLMs) that can call external tools are beginning to appear at user facilities, where they have been used for tasks such as sample alignment and experiment preparation \mbox{\cite{chen2026,hellert2025}}. Most discussion of these systems centers on the model itself. Building an agent for the NIST Center for Neutron Research (NCNR) suggested that a different question matters more, which is what a facility needs to have in place before an agent can be useful at all. The idea of SI-readiness extends the FAIR principles for data \mbox{\cite{wilkinson2016}}, and their application to machine-learning models and datasets \mbox{\cite{huerta2023}}, from the data themselves to the software through which a facility's data, metadata, and reduction tools are reached.

The NCNR runs 28 instruments and hosts hundreds of guest researchers each year, many of whom visit only occasionally and have to relearn the reduction software each time. Over many years, the facility has also built the systems around these measurements, including instrument schedules, catalogs of raw data and experiment metadata, logsheets, a personnel directory, and reduction services such as reductus \mbox{\cite{maranville2018}}. Each system is complete, but has its own interface. Much of the archived data also has little descriptive labeling. Standards such as NeXus \mbox{\cite{konnecke2015}} settle the file format, but old data is still difficult to find.

A language model cannot replace any of this. On its own it tends to hallucinate when asked facility-specific questions \mbox{\cite{ji2023}}. What it can do is sit on top of the existing systems and make them easier to use. Because the agent reads the description of every tool it has, a user can describe what they need in plain language and be pointed to a service they may never have heard of. A user preparing for an experiment can also ask, in one conversation, when their beam time is, what they measured on a previous visit, where those files are, and what the earlier data look like when reduced again, even though each answer comes from a different system.

The same tools could later support longer tasks that run with less supervision, such as reducing each new file as it is written during an experiment. CHRNS-SI does not do this yet, but most of what such a task would need already exists as tools. Being able to ask questions in one's own language is a smaller benefit by comparison, since English remains the working language of international science and most visiting researchers read it well.

\subsection{Related work}\label{sec:related}

Tool-augmented language model agents have been applied across the experimental sciences over the past three years. ChemCrow couples a language model to eighteen chemistry tools and demonstrates that tool grounding substantially reduces incorrect chemical reasoning relative to the model by itself \cite{bran2024}. Coscientist extends this pattern to closed-loop experimentation, planning and executing reactions on automated hardware \cite{boiko2023}. Within large-scale user facilities, agent systems have been deployed for X-ray sample alignment at a synchrotron beamline \cite{chen2026} and for multistage experiment preparation at a particle accelerator, where an agent reduced preparation time by roughly two orders of magnitude \cite{hellert2025}. Language models have also been used to generate instrument control software directly from natural language specifications \cite{febba2025}. Analysis-focused work in scattering includes machine-learning-based fitting of neutron reflectometry data \cite{rentzsch2026} and SasAgent, a multi-agent artificial intelligence system for small-angle scattering data analysis \cite{ding2026}. This work targets the surrounding infrastructure of scheduling, retrieval, and documentation.

Most reports of these systems describe what the agent achieves once it is connected to its tools. CHRNS-SI is more modest in scope. It is able to run reduction software, search databases, and check live facility information, but it cannot operate an instrument, and none of its tools adds a new scientific capability. That makes it a good case for asking what existing infrastructure an agent actually depends on.

\subsection{Contributions}\label{sec:contributions}

This paper presents CHRNS-SI, an agent that connects an LLM, hosted on premises by default, to the NCNR's existing software and data through the Model Context Protocol (MCP) \mbox{\cite{mcp2024}}, as a case study in facility SI-readiness. Section~\mbox{\ref{sec:architecture}} describes the agent. Section~\mbox{\ref{sec:tools}} describes its 20 tools, which cover Retrieval-Augmented Generation (RAG) over facility documentation, facility database queries, and automation of the reductus reduction service, and notes how much of the work existing infrastructure had already done for each. Section~\mbox{\ref{sec:replication}} describes recommendations that other facilities can use to improve their own readiness.

\section{System architecture}\label{sec:architecture}

\begin{figure}[htbp]
  \centering
  \includegraphics[width=0.6\textwidth]{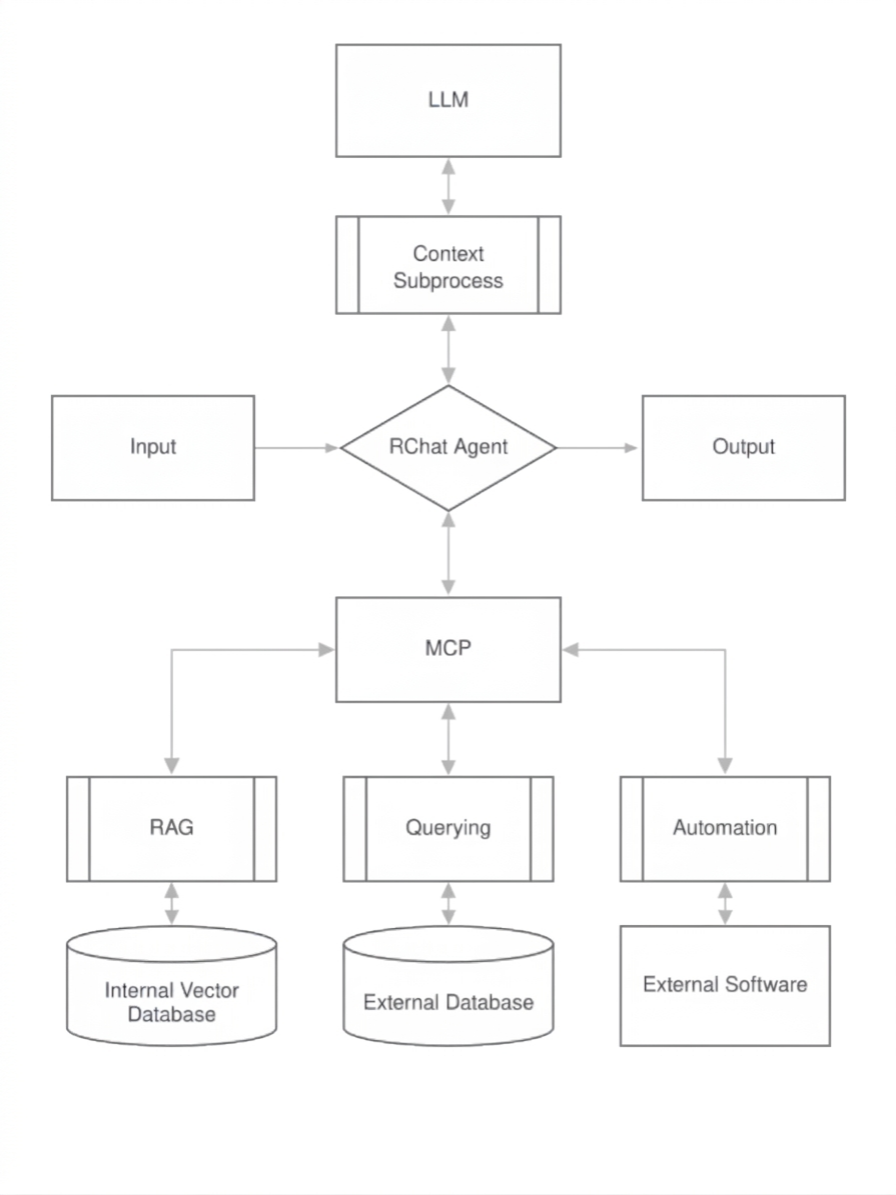}
  \caption{CHRNS-SI workflow. A natural-language input is combined with the system prompt and the contents of the persistent memory store before reaching the LangGraph-routed agent. The agent iterates over tool selection against the MCP server, which sends calls to the RAG, database querying, or external automation tool families. This loops until the end of the pass. A context subprocess updates long-term and persistent memory at the end of each pass.}
  \label{fig:workflow}
\end{figure}

\subsection{Language model backend}\label{sec:backend}

By default, the agent is powered by RChat, which was piloted by NIST's Software and Systems Division for the NIST community and serves as NIST's interface to a set of open-weight language models that run locally on NIST computing clusters. RChat allows members of the community to use RChat-hosted language models without exhausting a pre-allocated token budget. This configuration keeps default inference within the NIST network. It is reachable through a web chat interface or a REST API, which CHRNS-SI uses. CHRNS-SI uses two of the hosted models. The gpt-oss-120b model \cite{openai2025gptoss} drives the agent loop and selects tools. The Gemma-4-31B-it model \cite{gemma2026} normalizes source documents for retrieval and rewrites terse queries before retrieval (Section~\ref{sec:rag}). Gemma-4-31B-it was not used for the agent loop because it returned an empty tool call whenever two or more tools were available to it.

The inference model for the agent loop is changeable by the user. In the CHRNS-SI web interface, a user who enters their own API key for OpenAI, Anthropic, or Google can select one of that provider's models in place of an RChat model. The key is kept in the user's browser and sent with each request rather than stored on the CHRNS-SI server, and a new agent is built for each request from the selected model and key. When an external model is selected, the conversation, including tool outputs such as directory entries and raw-data metadata, is sent to that provider and leaves the NIST network. The system prompt, the MCP tools, and the context store are the same whichever model is selected. Document normalization, query rewriting, and the context agent run on RChat regardless of the selected model, and embeddings are computed locally (Section~\mbox{\ref{sec:rag-pipeline}}).

\subsection{Agent loop}\label{sec:agent-loop}

Figure~\ref{fig:workflow} shows a single pass. The input is any natural-language statement from the user. Before it reaches the agent, a preset system prompt and all items in the SQLite persistent memory are prepended to it to form instructions to create a personalized per-chat LangGraph agent instance \cite{langgraph}.

The agent then loops over tool selection, working from the MCP tool descriptions. MCP is an open standard, introduced in 2024, for exposing external tools, resources, and data sources to language models through a uniform interface \cite{mcp2024}. Because the agent connects to a single MCP server endpoint, a new facility tool can be added by registering it with that server, without changes to the agent.

When the agent selects a tool, the model returns the tool name and a JSON object of arguments that conforms to the input schema the MCP server publishes for that tool. The MCP server validates the arguments and executes the call; for tools that wrap facility web services, the call becomes an HTTP request built from that service's OpenAPI specification. On receiving the tool output as a JSON object, the agent reviews all the information it has, including the prompt it received, and decides whether to collect more information or to respond to the user. Tool errors, including request timeouts, are returned to the agent, which can retry, choose another tool, or report the failure. The model--tool loop is limited to 100 graph steps. When the agent responds, the context agent is invoked to update the long-term and persistent context for the next pass.

The graph of reasoning steps with tool calls follows the ReAct paradigm \cite{yao2023}. LangGraph fixes the control flow of the loop, that is, the states the agent can be in and the transitions allowed between them, but the model's choices within that flow remain stochastic. Constraining the flow limits where an unsupported answer can arise, but it does not prevent hallucination. To make hallucinations detectable, the architecture also provides an auditable control flow in which every tool call is logged and displayed to the user, so that an unsupported claim can be traced to the tool output that did or did not support it.

\subsection{Context management}\label{sec:context}

\begin{figure}[htbp]
  \centering
  \includegraphics[width=0.6\textwidth]{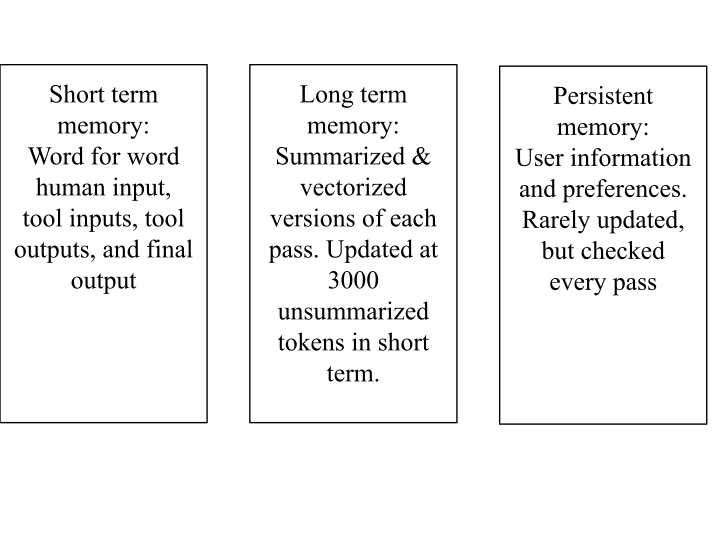}
  \caption{The CHRNS-SI context store. Short-term memory retains verbatim inputs, tool calls, tool outputs, and final responses. Long-term memory holds summarized and embedded representations of each pass, written when unsummarized short-term content exceeds 3,000 tokens. Persistent memory holds durable user facts and is consulted on every pass.}
  \label{fig:context}
\end{figure}

CHRNS-SI operates with a separate context agent in order to increase response accuracy and to personalize the user experience. Three tiers of contextual information are stored (Figure~\ref{fig:context}): short-term memory, which stores the exact inputs, outputs, tool calls, and tool responses; long-term memory, which is a compacted version of short-term memory, summarized and embedded into a vector database; and persistent memory, which stores durable facts about the user such as name and role or preferred output formats. The tiering follows the general strategy of paging a bounded context window against larger external stores, as formalized in MemGPT \cite{packer2023}.

At the end of each pass, which is one input-to-output cycle, if the unsummarized short-term context exceeds 3,000 tokens, the context agent creates a short summary of what happened, including key topics, actionable information, and temporal scope. It then embeds this into a memory vector database. This database is searched on every turn. The context agent also extracts durable facts to store in the persistent SQLite memory.

Short-term memory is never cleared unless the conversation is deleted in order to maintain past conversation history; however, only the most recent 3,000 is ever fed into the inference model at any given time. This set is constantly updated during every tool call, even within passes, since the live tool inputs and outputs are added to the most recent short term context. The short-term context limiting function also omits stored tool outputs when it sends it into the agent, since tool outputs are often long and would fill the prompt with unnecessary detail. That detail can be recovered by calling the tool again, although live sources such as the helium inventory may then return updated values.

Long-term and short-term memory are independent across conversations, while persistent memory persists across all conversations and can be viewed, edited, or wiped through a user-facing GUI.

\section{MCP tools}\label{sec:tools}

There are three main categories of MCP tools implemented in the system: retrieval over NCNR documentation, querying of external facility databases, and automation of external reduction software. This section explains all the tools in more detail.

Certain tool ideas, such as a beam activation calculator, were purposefully excluded from the agent. Due to the possibility of an inaccurate answer from the agent, tools which could cause physical harm if misused were removed from the available list.

\subsection{gen\_chunks (Retrieval-Augmented Generation)}\label{sec:rag}

RAG supplements a language model's learned knowledge with material retrieved from an external corpus at inference time \cite{lewis2020,gao2024}. For a facility whose documentation changes faster than any model release cycle, it is important that the corpus can be updated without retraining.

\begin{figure}[htbp]
  \centering
  \includegraphics[width=0.6\textwidth]{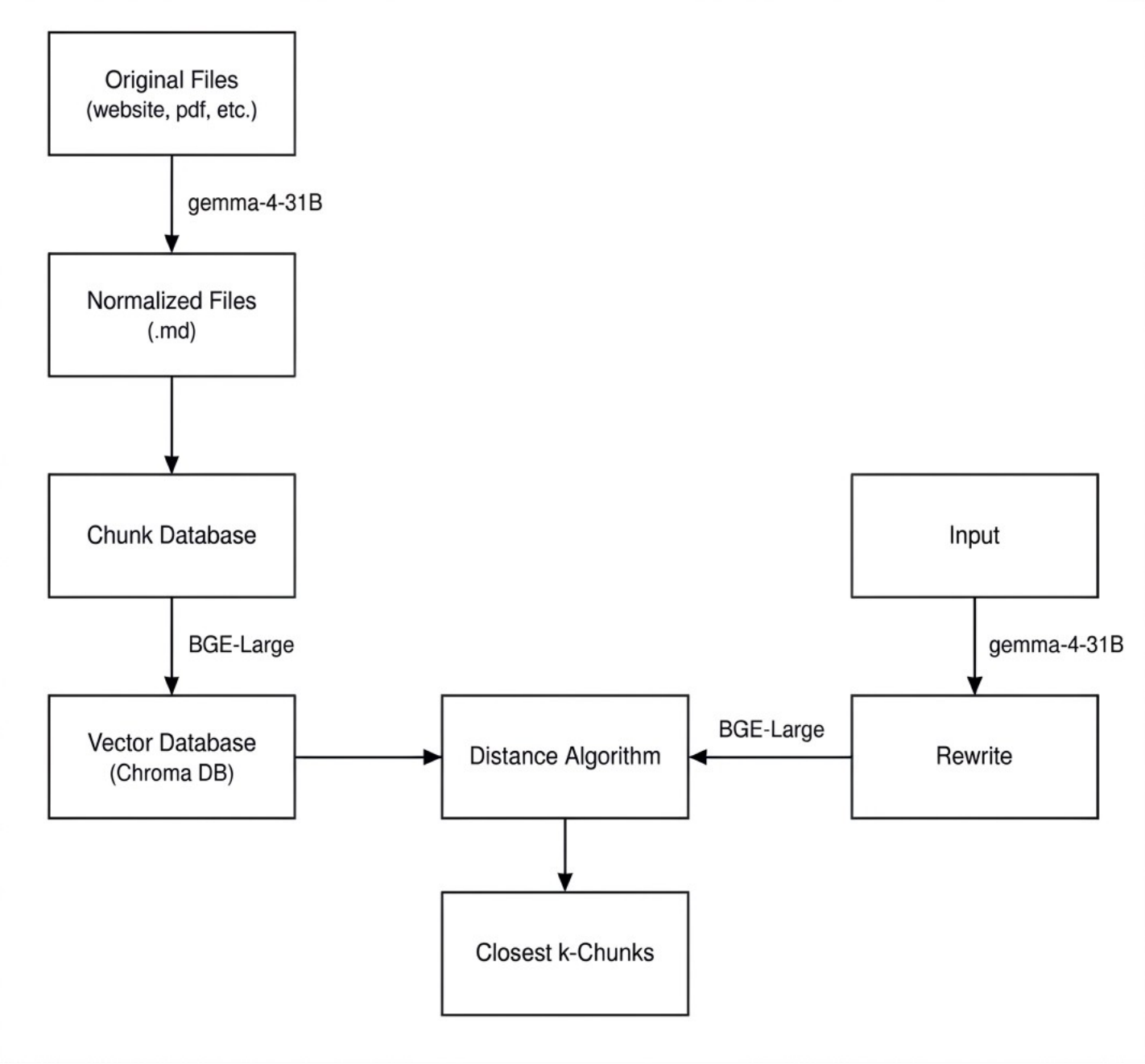}
  \caption{Indexing and inference phases of the RAG pipeline. Source documents are normalized to Markdown by Gemma-4-31B-it, segmented into heading-aware chunks, embedded with BGE-Large, and stored in a Chroma vector database. At inference, queries are first rewritten by Gemma-4-31B-it, the query is then embedded by BGE-Large and the $k=3$ nearest chunks by cosine distance are returned, with a 0.5 cutoff.}
  \label{fig:rag}
\end{figure}

\subsubsection{RAG pipeline}\label{sec:rag-pipeline}

Figure~\ref{fig:rag} presents the overall structure of the RAG system, which comprises an indexing phase and an inference phase. During indexing, source materials from the NCNR corpus, such as commonly viewed web pages, PDFs, and documentation files, are converted to a normalized Markdown format using Gemma-4-31B-it. Representative corpus entries include the pages describing the use of reduction tools such as reductus \cite{maranville2018} and IGOR Pro SANS and USANS macros \cite{kline2006}. Normalized documents are segmented into chunks of approximately 1,200 to 4,000 characters using a heading-aware strategy, encoded with the BGE-Large model \cite{xiao2023} served locally through Ollama \cite{ollama}, and stored in a Chroma vector database \cite{chroma}. The current corpus contains 83 normalized documents, distributed over 215 chunks.

For inference, queries are first rewritten by Gemma-4-31B-it into a fuller form, and the query is then encoded with the same BGE-Large model and compared using a cosine distance search (range 0--2) to the stored chunks within the Chroma vector database. The rewriter expands common acronyms and removes redundancies in the query. The $k=3$ closest chunks are retrieved and concatenated into a single output for the \tool{gen\_chunks} tool. Each chunk must also be within the maximum distance limit of 0.5 in order to be passed along to the inference model. As the knowledge base is external to the model parameters, the corpus can be updated by re-running the indexing process.

\subsubsection{Design rationale}\label{sec:rag-rationale}

A major design decision made for the RAG pipeline was to normalize documents using an instruction-tuned LLM rather than a conventional Markdown converter. When the task was first attempted using a Markdown converter, the converter had difficulty in processing multi-column layouts, and each file required human input to organize. In testing with an LLM, these issues were not present. For these reasons, it was decided to use an LLM to normalize documents.

The chunking process and $k$ were tuned after testing various combinations of $k$ values and chunking strategies. Evaluation found that performance flattened after $k=3$. BGE-Large maps document chunks and rewritten queries into a shared vector space for retrieval \cite{xiao2023}.

\subsection{External database querying}\label{sec:querying}

The NCNR has many databases with differing data topics, instrument coverage, and formats. This section describes the general design of the querying tools, and Table 1 lists the tools.

The key design principle was to use existing search infrastructure rather than rebuild it. Many NCNR databases are already reachable through HTTP-addressable REST APIs, so these endpoints were wrapped as MCP tools. The agent therefore queries the NCNR databases indirectly through the same APIs, never accessing them directly. Other sources, like the NG7 schedules, had no API and were published only as web pages. For those, scraping tools were created in Python to convert the pages into CSV before querying.

\begin{table}[htbp]
  \caption{Implemented database querying tools}
  \label{tab:query-tools}
  \begin{center}
  \begin{tabularx}{\textwidth}{@{}lX@{}}
    \toprule
    Tool & Description \\
    \midrule
    \tool{get\_schedule}               & Retrieves the current schedule for most NCNR instruments \\
    \tool{search\_instrument\_schedule} & Retrieves historical schedules for NG7, NGB30, or BT5 \\
    \tool{find\_experiment\_logsheet}  & Locates the PDF logsheets for the NG7 and NGB30 instruments \\
    \tool{inspect\_raw\_files}         & Reads and summarizes the contents of NeXus raw data files \\
    \tool{get\_sample\_status}         & Retrieves the live status and location of a chemical sample stored in the NCNR \\
    \tool{search\_user\_by\_name}      & Searches the NIST Lightweight Directory Access Protocol (LDAP) directory by name and nickname \\
    \tool{advanced\_ldap\_query}       & Searches the NIST LDAP directory across 30+ fields \\
    \tool{get\_helium\_inventory}      & Returns live helium inventory at the NCNR \\
    \bottomrule
  \end{tabularx}\
  \end{center}
\end{table}

\begin{figure}[htbp]
  \centering
  \includegraphics[width=1\textwidth]{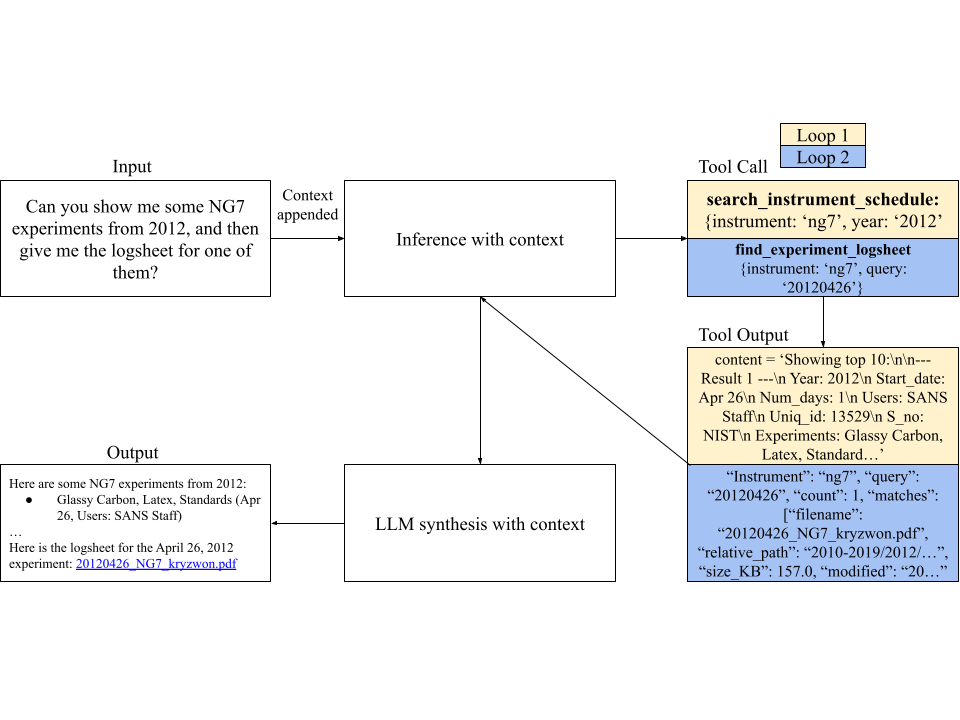}
  \caption{CHRNS-SI Database querying example 1. An input is sent into the inference agent, in this case the "gpt-oss-120b" model was called from RChat. Since this was done in a new conversation with persistent memory cleared, there was no accumulated context. This input was selected in order to showcase some querying tools, and no arguments were manually corrected. The logsheet pdf was inspected and successfully pointed to the correct file. This was the first attempt on October 14, 2026, done by Alan Munter. The returned file was inspected by Arin Joshi, and was verified to be correct by format, experiment date, and user name. The \tool{search\_instrument\_schedule} call took 0.18s, the \tool{find\_experiment\_logsheet} call took 4.85s, and the inference model calls overall took 2.40s, with 2 calls. The total time of this pass was 7.43s.}
  \label{fig:database-query-example1}
\end{figure}

\begin{figure}[htbp]
  \centering
  \includegraphics[width=1\textwidth]{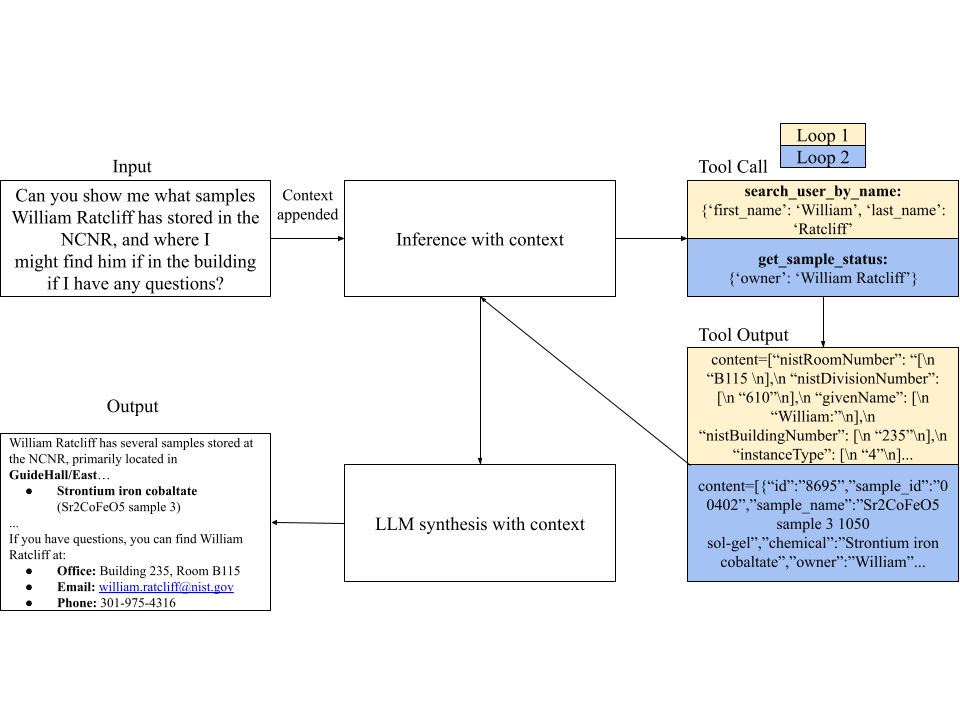}
  \caption{CHRNS-SI Database querying example 2. An input is sent into the inference agent, in this case the "gpt-oss-120b" model was called from RChat. This was done in the same conversation as the example 1 shown in Figure 4, so the tool has accumulated some context. This input was selected in order to showcase some querying tools, and no arguments were manually corrected. The output given was verified by Arin Joshi. This was the first attempt on October 14, 2026, done by Alan Munter. The \tool{search\_user\_by\_name} call took 0.34s, the \tool{get\_sample\_status} call took 5.06s, summing to 5.40s of tool calls, and the inference model calls overall took 5.70s, with 2 calls. The total time of this pass was 11.10s.}
  \label{fig:database-query-example2}
\end{figure}

\subsection{External automation through the reductus API}\label{sec:reductus}

The effort required to integrate a tool with the agent was determined largely by the interface the tool already provided. Among the databases described in Section~\ref{sec:querying}, those with an existing search backend required only a thin MCP wrapper, whereas sources available only as web pages, such as the NG7 schedules, required dedicated scrapers before they could be queried. reductus \cite{maranville2018}, the reduction service for the NCNR reflectometers, represented the opposite case. All calculations performed in its browser interface are executed through calls to its backend API, and integration with CHRNS-SI therefore required neither a new API nor any modification of reductus.

\subsubsection{Features of reductus that enabled integration}\label{sec:reductus-design}

Several design decisions in reductus made this possible. The reductus server is stateless, and for every calculation the browser sends the complete dataflow diagram to the server as a JSON document by HTTP POST. A reduction is therefore fully specified by a single JSON object, and the agent's task is reduced to constructing and submitting that object. On connection, the web client retrieves the available data stores, reduction modules, and predefined templates from the server, and the inputs, control parameters, data types, and units of each module are encoded in the structured documentation. The agent is able to obtain the same information through \tool{list\_instruments}, \tool{get\_instruments}, and \tool{list\_reduction\_templates}, so descriptions of the reduction steps did not need to be written within CHRNS-SI.

Intermediate results are cached under a hash of each step's inputs and code version, so that when the agent resubmits a template with a single modified parameter, only the affected steps are recomputed. The full dataflow diagram is also written into the header of every saved output file, providing a complete provenance record for each agent-generated reduction. Owing to this existing infrastructure, CHRNS-SI was integrated with reductus without modification to the reductus codebase. 

This experience suggests that the principal prerequisite for incorporating SI into facility software is a mature, programmatically accessible interface. Software that already exposes such an interface can be adapted for agent use with modest development effort, whereas software accessible only through a graphical interface must first be provided with one. A well-structured API additionally supports the discovery of existing capabilities. Because reductus exposes its modules, templates, and parameters through its API, the agent can inform users of reduction steps and options of which they may not have been aware. Functionality that would otherwise be available only to users familiar with the API becomes accessible through natural-language queries.

\begin{table}[htbp]
  \caption{reductus automation tools}
  \label{tab:reductus-tools}
  \begin{center}
  \begin{tabularx}{\textwidth}{@{}lX@{}}
    \toprule
    Tool & Description \\
    \midrule
    \tool{generate\_plot}             & Plots a given set of points \\
    \tool{list\_instruments}          & Lists instruments available for reduction \\
    \tool{get\_instruments}           & Returns the reduction modules for a given template \\
    \tool{list\_datasources}          & Returns the path of desired data held in reductus \\
    \tool{list\_datafiles}            & Browses available raw data files \\
    \tool{find\_raw\_data\_paths}     & Finds raw data files by experiment ID \\
    \tool{list\_reduction\_templates} & Returns the nodes within a reduction template \\
    \tool{get\_file\_intent}          & Determines the node to which a given file belongs \\
    \tool{reduce\_files}              & Executes a reduction from a fully populated template \\
    \tool{plot\_reduction}            & Plots the output of a reduction \\
    \tool{export\_reduction}          & Opens reductus with the reduction pre-loaded \\
    \bottomrule
  \end{tabularx}
  \end{center}
\end{table}

\begin{figure}[htbp]
  \centering
  \includegraphics[width=1\textwidth]{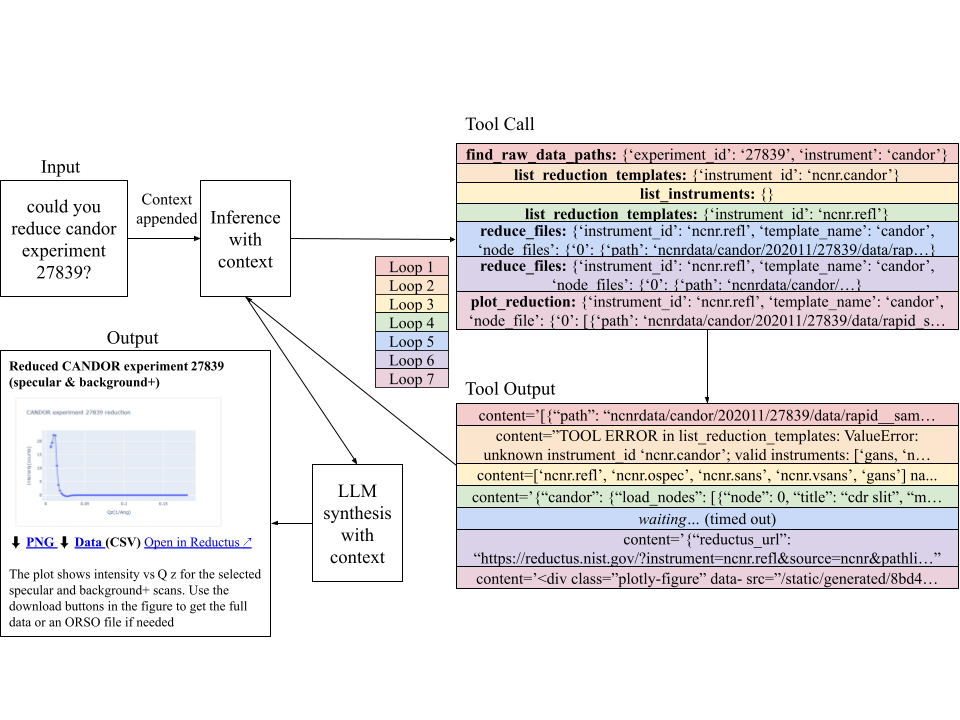}
  \caption{CHRNS-SI Reductus automation example 1. An input is sent into the inference agent, in this case the "gpt-oss-120b" model was called from RChat. This was done in a new conversation with persistent memory cleared, so the tool has accumulated no context. This input was selected in order to showcase the full Reductus automation pipeline, and no arguments were manually corrected, but in this example loops four and six ran repeated functions with corrected inputs, which were decided by the inference model with context of earlier calls not working. The fourth call changed the instrument identifier, and the sixth call changed filepaths. The output given was verified by Arin Joshi by manually running reduction in Reductus separately. This was the first attempt on October 14, 2026, done by Alan Munter. The \tool{find\_raw\_data\_paths} call took 0.73s, the first \tool{list\_reduction\_templates} call took 0.00s, the \tool{list\_instruments} call took 0.00s, the second  \tool{list\_reduction\_templates} call took 0.00s, the first \tool{reduce\_files} call hit the fixed 30s timeout limit, the second \tool{reduce\_files} call took 0.44s, and the \tool{plot\_reduction} call took 0.66s, summing to 1.83s of tool calls plus a 30 second timed out call. The inference model calls overall took 12.28s, with 8 calls. The total time of this pass including the timed out tool call was 44.11s.}
  \label{fig:reductus-automation-example1}
\end{figure}

The \tool{export\_reduction} tool was included so that the agent's output is not treated as final. It returns a link that opens reductus with the reduction pre-loaded, allowing the user to inspect the result and correct it where necessary within familiar software.

\section{Replication at other user facilities}\label{sec:replication}

The approach described here is portable to any user facility whose software infrastructure already exists in a programmatically reachable form. None of the tools in this system added any scientific capability; they surfaced what was already there. When tools were available only through a graphical front end, the first step was to make them programmatically reachable.

Table~\ref{tab:readiness} lists, for the instruments currently represented in the tool layer, which facility services the agent can reach. Access to schedules and to the raw data catalog, which rests on long-standing facility services, is nearly universal, whereas documentation and automated reduction are available for only a subset of instruments.

\begin{table}[htbp]
  \begin{center}
  \footnotesize
  \begin{tabular}{@{}lccccccc@{}}
    \toprule
    Instrument & Schedule & Catalog & NeXus & History & Logsheets & Documents & Reduction \\
    \midrule
    CANDOR & $\bullet$ & $\bullet$ & $\bullet$ &  &  & 7 & $\bullet$ \\
    MAGIK & $\bullet$ & $\bullet$ & $\bullet$ &  &  & 10 & $\bullet$ \\
    PBR & $\bullet$ & $\bullet$ &  &  &  & 1 & $\bullet$ \\
    VSANS & $\bullet$ & $\bullet$ & $\bullet$ &  &  & 7 &  \\
    NGB 30 m SANS &  & $\bullet$ & $\bullet$ & $\bullet$ & $\bullet$ & 1 &  \\
    NG7 30 m SANS & $\bullet$ & $\bullet$ &  & $\bullet$ & $\bullet$ & 3 &  \\
    NGB 10 m SANS & $\bullet$ & $\bullet$ & $\bullet$ &  &  & 1 &  \\
    BT-5 USANS & $\bullet$ & $\bullet$ &  & $\bullet$ &  & 1 &  \\
    BT-7 & $\bullet$ & $\bullet$ &  &  &  & 14 &  \\
    NSE & $\bullet$ & $\bullet$ &  &  &  & 7 &  \\
    MACS & $\bullet$ & $\bullet$ & $\bullet$ &  &  & 2 &  \\
    BT-1 & $\bullet$ & $\bullet$ &  &  &  & 4 &  \\
    BT-8 & $\bullet$ & $\bullet$ &  &  &  & 2 &  \\
    HFBS & $\bullet$ & $\bullet$ &  &  &  &  &  \\
    DCS & $\bullet$ & $\bullet$ &  &  &  &  &  \\
    BT-4 FANS & $\bullet$ & $\bullet$ &  &  &  &  &  \\
    PHADES & $\bullet$ & $\bullet$ &  &  &  &  &  \\
    BT-2 neutron imaging & $\bullet$ &  &  &  &  & 2 &  \\
    Cold neutron imaging &  &  &  &  &  & 1 &  \\
    \bottomrule
  \end{tabular}
  \end{center}
  \caption{Facility services reachable by CHRNS-SI for each instrument represented in the tool layer. A bullet indicates that the service is available to the agent. Schedule: current schedule lookup. Catalog: raw data files returned by the facility metadata service. NeXus: raw files in NeXus format, which the agent can inspect. History: historical schedule assembled from web pages. Logsheets: scanned experiment logsheets. Documents: number of normalized documents in the retrieval corpus. Reduction: automated reduction through reductus.}
  \label{tab:readiness}
\end{table}

For replication, two properties of CHRNS-SI are recommended. The first is the scope limit: no tool in CHRNS-SI grants the agent control over instrumentation. The second is transparency of tool use. Every tool call the agent makes is surfaced to the user, so that a claim in the agent's response can be checked against the tool output that produced it. This matters because a tool-accessing agent without transparency is vulnerable to attacks such as indirect prompt injection \cite{greshake2023}. To protect against such failures, every tool call and output must be visible to the user.

\section{Conclusion}\label{sec:conclusion}

CHRNS-SI shows that connecting a language-model agent to a user facility depends mainly on what the facility has already built. Most of the agent's 20 tools are thin wrappers over services that the NCNR developed over many years, and the most extensive integration, with reductus, required no change to the service at all. On that foundation, the agent adds discoverability of tools and options that users did not know existed, composability across services that were previously used separately, and a tool layer on which agentic workflows can later be built. The architecture itself, which combines MCP for tool access, LangGraph routing with visible tool calls, and a three-tier context store, is general and could be reproduced at other facilities; what cannot be reproduced quickly is the underlying infrastructure. Facilities preparing for SI integration may therefore gain more from investing in programmatic access, self-describing APIs, and consistent metadata than from adopting a more capable model.

\begin{acknowledgements}
Claude Code (Anthropic) was used to assist with writing parts of the CHRNS-SI source code, and Claude (Anthropic) was used to help edit the manuscript and to draft revisions to its framing. The authors reviewed, tested, and revised all LLM-assisted code and text, and take full responsibility for this work. Certain commercial products are identified in this paper in order to specify the computational procedures adequately. Such identification is not intended to imply recommendation or endorsement by the National Institute of Standards and Technology, nor is it intended to imply that the products identified are necessarily the best available for the purpose.
\end{acknowledgements}

\section*{Author contributions}
The project was conceived by A.M., B.B.M., and W.D.R. A.J. designed and implemented the external database querying tools (Section~\ref{sec:querying}), implemented Model Context Protocol throughout the software (Section~\ref{sec:tools}), and wrote the original draft of the manuscript. M.Y. designed and implemented the Retrieval-Augmented Generation pipeline (Section~\ref{sec:rag}). A.J. and M.Y. both worked on the reductus automation tools (Section~\ref{sec:reductus}) and designed and implemented the agent loop and the three-tier context management system (Sections~\ref{sec:agent-loop}, and~\ref{sec:context}). All authors participated in discussions about the project and in the writing of the paper, and approved the final version.

\begin{funding}
This work was supported by the NIST Center for Neutron Research and by the Center for High Resolution Neutron Scattering (CHRNS), a partnership between the National Institute of Standards and Technology and the National Science Foundation under Agreement No.~DMR-2010792.
\end{funding}

\ConflictsOfInterest{The authors declare that there are no conflicts of interest.}

\DataAvailability{The CHRNS-SI source code will be made publicly available on GitHub upon journal publication. The deployed service and the facility databases it queries are hosted within the NIST network.}

\bibliography{iucr}

\end{document}